\documentclass[
 reprint,
 superscriptaddress,
 amsmath,amssymb,
 aps,
 pra
]{revtex4-2}

\usepackage[utf8]{inputenc}
\usepackage[T1]{fontenc}
\usepackage{amsmath,amssymb,amsfonts}
\usepackage{graphicx}
\usepackage{dcolumn}
\usepackage{bm}
\usepackage{physics}
\usepackage{xcolor}
\usepackage{algorithm}
\usepackage[noend]{algpseudocode}
\usepackage{hyperref}

\newcommand{\affA}{State Key Laboratory of Artificial Microstructure and Mesoscopic Physics, School of Physics, Peking University, Beijing 100871, China}
\newcommand{\affB}{Max Planck Institute for the Physics of Complex Systems, N\"othnitzer Str.~38, 01187 Dresden, Germany.}
\newcommand{\affC}{Theoretical Physics III, Center for Electronic Correlations and Magnetism,
		Institute of Physics, University of Augsburg, 86135 Augsburg, Germany.}
\begin{document}

\title{Measurement-Efficient Strategy for an Adaptive Trotter Algorithm}

\author{Silin Ren}
 \affiliation{\affA}
 \author{Marin Bukov}
    \affiliation{\affB}
	\author{Markus Heyl}
 \affiliation{\affC}
	\author{Roderich Moessner}
    \affiliation{\affB}
\author{Hongzheng Zhao}
\email{hzhao@pku.edu.cn}
 \affiliation{\affA}

\date{\today}

\begin{abstract}
Many quantum algorithms rely on measurement-based feedback to adaptively optimize control parameters. In digital quantum simulation, the adaptive Trotterization algorithm follows this paradigm by dynamically adjusting the Trotter step size while constraining deviations in conserved quantities. 
On quantum hardware, estimating state-dependent error profiles requires repeated measurements at every evolution step, posing a practical bottleneck to implementing ADA-Trotter.
Here, we address this by developing a measurement-efficient framework that combines Derandomized Classical Shadows with Bayesian Optimization.
We find that, despite their strong state dependence, Trotter error profiles are well approximated by low-order polynomials, a structure rooted in the Magnus expansion of the Trotterized evolution.
Exploiting this physical structure in a Bayesian surrogate model allows us to concentrate measurements on identifying the largest permissible time step without reconstructing the entire error profile.
We demonstrate our approach in a non-integrable quantum Ising chain, accurately reproducing many-body dynamics while reducing the measurement cost by more than an order of magnitude compared with direct polynomial fitting.
More broadly, our results highlight how physics-informed classical analysis can enable measurement-efficient feedback in
adaptive and variational quantum algorithms.
\end{abstract}

\maketitle

\section{Introduction}
\label{sec:Introduction}

In digital quantum simulation (DQS), continuous time evolution is approximated by sequences of quantum gates, commonly through Trotterization~\cite{lloyd1996universal,georgescu2014quantum,campbell2019random,daley2022practical,zeng2025simple,murota2026unbiased,liu2026ordering}.
Consider a many-body Hamiltonian $H=\sum_{\alpha=1}^{N}H_{\alpha}$, where $N$ denotes the number of Hamiltonian terms.
The short-time evolution operator $U(\delta t)=e^{-i\delta t H}$ can be approximated by the Trotter-Suzuki formula
$U_T(\delta t)=\prod_{\alpha=1}^{N}e^{-i\delta t H_{\alpha}}$~\cite{suzuki1991general},
where $\delta t$ is the Trotter step size.
Long-time dynamics can then be simulated by repeatedly applying $U_T(\delta t)$.
However, since the Hamiltonian terms generally do not commute, $[H_{\alpha},H_{\beta}]\neq 0$, Trotterization introduces errors that can be suppressed by reducing $\delta t$.
On noisy intermediate-scale quantum devices~\cite{preskill2018quantum}, this leads to a fundamental tradeoff between simulation accuracy and circuit depth: smaller Trotter steps suppress discretization errors~\cite{berry2007efficient,childs2021theory,chen2026error,mizuta2026theory}, but require more quantum gates to reach a given evolution time, thereby increasing the accumulation of hardware errors.

To mitigate this tradeoff, the adaptive Trotterization (ADA-Trotter) algorithm was recently proposed~\cite{zhao2023making}. By dynamically adjusting the Trotter step size, ADA-Trotter exploits a self-correction mechanism to suppress simulation errors, enabling long-time evolution with a reduced quantum gate budget.
Specifically, at each evolution step, the algorithm selects the largest permissible step size such that the deviations of conserved quantities, such as the energy and its variance, remain within prescribed error bounds. Implementing this feedback mechanism on quantum hardware therefore requires accurate and efficient estimation of the energy density $\mathcal{E}(\delta t)$ and energy variance density $\delta\mathcal{E}^2(\delta t)$ over a range of candidate step sizes, starting from the instantaneous time-evolved quantum state.

On quantum hardware, estimating expectation values requires repeated circuit measurements, posing a practical bottleneck to implementing ADA-Trotter for two main reasons.
(i) Estimating conserved quantities from finite-shot measurements introduces statistical fluctuations that can affect step-size selection.
In particular, evaluating the energy variance density $\delta\mathcal{E}^2$ involves numerous Pauli operators with incompatible measurement bases, potentially requiring substantial measurement resources even at a single candidate step size~\cite{crawford2021efficient,kokail2019self}.
(ii) The dependence of the energy density $\mathcal{E}(\delta t)$ and energy variance density $\delta\mathcal{E}^2(\delta t)$ on the candidate step size $\delta t$---referred to hereafter as the energy and energy variance \textit{error profiles}---varies with the instantaneous quantum state and must therefore be reassessed throughout the evolution.
A straightforward approach based on densely sampling these profiles at every evolution step can introduce considerable measurement overhead.
Minimizing this measurement overhead is essential to maximizing the utility of ADA-Trotter on present-day quantum hardware.

In this work, we develop a measurement-efficient framework to resolve these issues, enabling the implementation of ADA-Trotter with limited measurement resources.
Our key insight is that selecting an appropriate Trotter step size does not require reconstructing the entire error profile.
Instead, it suffices to identify the threshold crossings at which errors in the conserved quantities exceed their prescribed error tolerances.
As we demonstrate, these critical boundaries can be efficiently located using only a small number of strategically selected measurements.

Specifically, for a given time-evolved quantum state, we first employ Derandomized Classical Shadows (DS)~\cite{huang2020predicting,huang2021efficient,elben2023randomized} to optimize the allocation of measurement bases~\cite{hadfield2022measurements,wu2023overlapped}, thereby reducing the statistical uncertainty in estimating conserved quantities.
Second, we develop a Bayesian Optimization (BO) strategy~\cite{shahriari2016taking,sauvage2020optimal,tamiya2022stochastic,wu2023preparing} that selectively probes regions near the threshold crossings~\cite{bryan2005active,gotovos2013active}, allowing suitable Trotter step sizes to be identified without reconstructing the entire error profile.
We find that low-order polynomials motivated by the Magnus expansion of the Trotterized evolution accurately capture the error profiles.
By incorporating this polynomial structure into the Bayesian surrogate model, we demonstrate how physical understanding of simulation errors can facilitate data-efficient optimization, enabling reliable step-size selection from sparse and noisy measurements.

We demonstrate that our framework enables ADA-Trotter to reliably reproduce the dynamics of a non-integrable quantum spin model.
For energy variance estimation, DS reduces the required measurement shot count by a factor of approximately $25$ compared with conventional projective measurements.
For adaptive step-size selection, BO reduces the shot count by an average factor of approximately $14$ compared with direct polynomial fitting of the error profile.
Together, these order-of-magnitude savings bring ADA-Trotter within practical experimental reach.

More broadly, our results highlight the importance of integrating quantum measurements with physics-informed classical analysis.
Such a hybrid quantum--classical strategy offers a promising route toward the measurement-efficient implementation of adaptive quantum algorithms on present-day quantum hardware, where feedback based on noisy measurements plays a central role~\cite{corcoles2021exploiting,cemin2026learning}.

\section{Adaptive Trotterization}

We briefly review the ADA-Trotter algorithm and explain its adaptive step-size selection criterion.
Starting from the state $|\psi_{t_m}\rangle$ at time $t_m$, the Trotterized evolution reads
$|\psi_{t_m}(\delta t)\rangle = U_T(\delta t) |\psi_{t_m}\rangle.$
To determine the next evolution step, ADA-Trotter evaluates the dependence of conserved quantities on a candidate step size $\delta t$,
\begin{equation}
\begin{split}
    \mathcal{E}(t_m,\delta t)
    &=
    L^{-1}
    \bra{\psi_{t_m}(\delta t)}
    H
    \ket{\psi_{t_m}(\delta t)},
    \\
    \delta\mathcal{E}^2(t_m,\delta t)
    &=
    L^{-1}
    \bra{\psi_{t_m}(\delta t)}
    H^2
    \ket{\psi_{t_m}(\delta t)}
    -
    L\mathcal{E}(t_m,\delta t)^2,
\end{split}
\end{equation}
where $L$ denotes the system size.
ADA-Trotter selects the largest permissible step size $\delta t_{m+1}$ such that both conserved quantities satisfy the prescribed error bounds,
\begin{equation}
\left|
\mathcal{E}(t_m,\delta t_{m+1}){-}\mathcal{E}_0
\right| {\leq} d_{\mathcal{E}}{,}
\ 
\left|
\delta\mathcal{E}^2(t_m,\delta t_{m+1}){-}\delta\mathcal{E}_0^2
\right| {\leq} d_{\delta\mathcal{E}^2}{,}
\label{eq:ada_bound}
\end{equation}
where $\mathcal{E}_0$ and $\delta\mathcal{E}_0^2$ denote the energy density and energy variance density of the initial state, respectively, while $d_{\mathcal{E}}$ and $d_{\delta\mathcal{E}^2}$ denote the corresponding error bounds.
This process will be implemented at each time $t_m$ and hence Eq.~\eqref{eq:ada_bound} ensures that the deviations of the conserved quantities remain small throughout the adaptive Trotter evolution.

Consequently, implementing ADA-Trotter on quantum hardware requires sufficient information about these error profiles over the candidate step-size interval $\delta t\in[0,\delta t_{\max}]$ at each evolution step.
Before developing an efficient measurement strategy to achieve this goal, we first examine the typical behavior of the error profiles.

\section{Trotter Error in Conserved Quantities}
\label{sec:profile}

For concreteness, we consider a paradigmatic non-integrable quantum Ising chain, $H {=} H_Z {+} H_X$, defined by
\begin{equation}
\label{eq:Hamiltonian}
        H_Z = J_z\sum_{j=1}^{L}\sigma_j^z\sigma_{j+1}^z {+} h_z\sum_{j=1}^{L}\sigma_j^z,\ 
H_X = h_x\sum_{j=1}^{L}\sigma_j^x,
\end{equation}
where $\sigma_j^x$ and $\sigma_j^z$ denote the Pauli operators at site $j$ ($\sigma_{L+1}^z = \sigma_1^z$), while $J_z$, $h_x$, and $h_z$ represent the interaction strength, transverse field, and longitudinal field, respectively.
The time evolution is implemented via the second-order Trotter decomposition,
\begin{equation}
    U_T(\delta t) = e^{-i H_X \delta t / 2} e^{-i H_Z \delta t} e^{-i H_X \delta t / 2}.
\end{equation}
The unitary evolution operator $U_T(\delta t)$ defines the effective Floquet Hamiltonian $H_F$ via $U_T(\delta t) = e^{-i H_F \delta t}$. 
Using the Magnus expansion, the effective Hamiltonian can be formally written as $H_F = H + \delta t^2 V_2 + \mathcal{O}(\delta t^4)$, with $V_2 = -\frac{1}{24} [H_X + 2H_Z, [H_Z, H_X]]$.
As for the energy density, by expanding the expectation value, the perturbed energy now becomes
\begin{equation}
    \begin{split}
        \mathcal{E}(t_m,\delta t) &= \frac{1}{L}\bra{\psi_{t_m}} H \ket{\psi_{t_m}} \\ &+ \frac{i \delta t^3}{L} \bra{\psi_{t_m}} [V_2, H] \ket{\psi_{t_m}} + \mathcal{O}(\delta t^4), 
    \end{split}
\end{equation}
with analogous expressions holding for the energy variance density $\delta\mathcal{E}^2(t_m,\delta t)$.

\begin{figure}[t]
    \centering
    \includegraphics[width=0.48\textwidth]{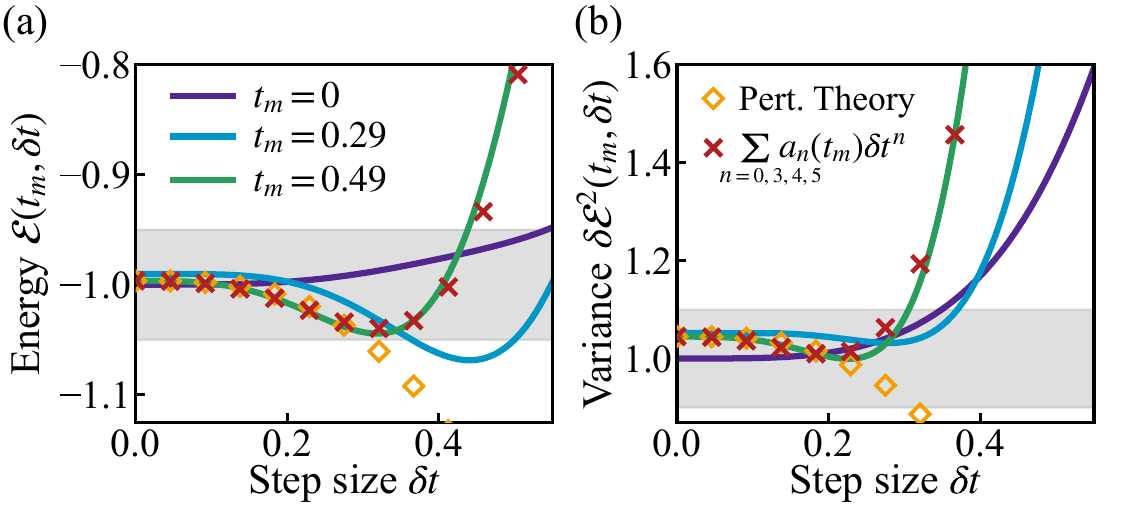}
    \caption{Error profile of energy density (a) and energy variance density (b) versus Trotter step size $\delta t$. Gray shaded regions indicate the prescribed error bounds. Different colored solid lines use $|\psi_{t_m}\rangle$ at various times $t_m$ obtained by ADA-Trotter.    For $t_m = 0.49$ (green), the leading-order perturbative prediction (yellow diamonds) deviates from the exact profile, while it is accurately captured by a higher-order polynomial fit (red crosses).
    Comparing $t_m = 0$ (purple), $0.29$ (blue), and $0.49$ (green) shows that the shape of the curves depends sensitively on the instantaneous state $|\psi_{t_m}\rangle$, requiring the profile to be re-evaluated at every step.
    System parameters are $J_z = 1$, $h_x = 1$, $h_z = 2$, and $L = 18$. The system is initialized in an all-spins-down state.}
    \label{fig:fig_profile}
\end{figure}

Conventional analyses of Trotter errors often focus on the leading-order contribution~\cite{suzuki1991general,berry2007efficient,childs2021theory}, which characterizes the asymptotic error scaling in the limit $\delta t\rightarrow 0$.
At intermediate step sizes relevant to practical quantum simulations, however, higher-order contributions can become significant~\cite{heyl2019quantum,sieberer2019digital}.
As illustrated in Fig.~\ref{fig:fig_profile} for $t_m=0.49$ (green), the leading-order perturbative predictions [of order $\mathcal{O}(\delta t^3)$, yellow diamonds] rapidly deviate from the exact energy density [panel (a)] and energy variance density [panel (b)], as $\delta t$ increases.
Remarkably, these profiles can still be accurately approximated by a low-order polynomial,
$\mathcal{E}(t_m,\delta t)\approx a_0(t_m)+\sum_{n=3}^{5}a_n(t_m)\delta t^n$,
with an analogous expression for $\delta\mathcal{E}^2(t_m,\delta t)$ (red crosses).
This demonstrates that a few higher-order terms can capture the nontrivial profile structure beyond the leading-order perturbative regime.

Another important observation is the state dependence of these profiles.
As shown in Fig.~\ref{fig:fig_profile}, the profiles of both $\mathcal{E}$ and $\delta\mathcal{E}^2$ vary substantially with the evolution time $t_m$, reflecting their dependence on the instantaneous quantum state.
While recent studies have developed state-dependent bounds on Trotter errors~\cite{sahinoglu2021hamiltonian,an2021time,gong2024complexity,zhao2025entanglement,zhou2026trotter}, our results highlight the importance of accounting for the evolving quantum state when determining the adaptive step size.
Importantly, the observed low-order polynomial structure provides a useful basis for efficiently reconstructing these state-dependent profiles from sparse measurements, as we discuss in the following section.

\section{Efficient Measurement Scheme for ADA-Trotter}
\label{sec:Measurement}
For generic non-integrable systems, obtaining such complex, state-dependent profiles numerically can be computationally demanding.
A seemingly efficient alternative is to use quantum hardware to generate the 
quantum states $U_T(\delta t)|\psi_{t_m}\rangle$ for a few choices of $\delta t$, measure their energy and variance experimentally,
and reconstruct the full profile using polynomial fitting.
In practice, however, this approach is highly sensitive to measurement noise.
Even small statistical errors at the sampled points can be amplified during fitting, causing deviations from the true profile unless each point is measured with high shot counts (see Appendix~\ref{app:BO_vs_PF} for fitting errors under measurement noise).

This measurement cost can be mitigated once we realize that ADA-Trotter does not require complete knowledge of the profile.
Instead, it suffices to identify the threshold-crossing point at which deviations in the conserved quantities exceed their prescribed error bounds.
Motivated by this observation, we develop a two-step noise-resilient scheme to lower the measurement cost:
First, for each step size $\delta t$, we employ Derandomized Classical Shadows to suppress the estimation fluctuation of conserved quantities.
Second, we adopt a Bayesian Optimization framework to identify a suitable step size iteratively without reconstructing the complete profile.

\begin{figure}[t]
    \centering
    \includegraphics[width=0.48\textwidth]{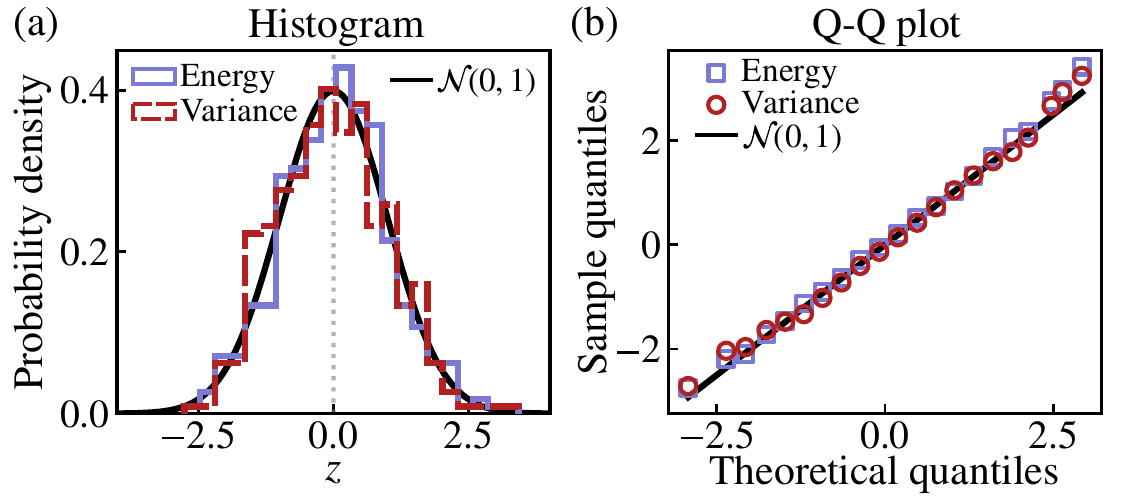}
    \caption{Distribution of finite-shot Derandomized Classical Shadows (DS) estimators.
    Panel (a) shows the probability density histograms of the standardized estimators $z$ for the energy density (purple) and energy variance density (red), together with the standard normal distribution $\mathcal{N}(0,1)$ (black curve).
    Panel (b) shows the corresponding Quantile-Quantile (Q-Q) plots. The approximate alignment with the diagonal indicates that the estimator fluctuations are close to Gaussian for the parameters considered.
    Hence, later in the Bayesian Optimization procedure described in Sec.~\ref{sec:bayesian_opt}, we will model finite-shot measurement fluctuations as Gaussian noise.
    The simulations use $L=18$, $J_z=1$, $h_x=1$, and $h_z=2$. The thermal pure quantum (TPQ) state is matched to the energy of the all-spins-down state. For each observable, the distribution is obtained from $400$ independent trials on the same TPQ state, with each trial using $M=500$ shots and $\epsilon^2=0.4$ in the DS selection bound.}
    \label{fig:shadow_gaussian}
\end{figure}

\subsection{Derandomized Classical Shadows}
\label{sec:Derandomized_shadows}

For given $(t_m,\delta t)$, ADA-Trotter monitors the energy density $\mathcal{E}$ and the energy variance density $\delta\mathcal{E}^2$.
The energy density is determined by the first moment of $H$, which contains only $\mathcal{O}(L)$ local terms.
In contrast, estimating the energy variance density requires the second moment $\langle H^2\rangle$, which contains $\mathcal{O}(L^2)$ multi-qubit Pauli operators.
To evaluate these Pauli operators on quantum hardware, each experimental shot measures individual qubits in local Pauli bases ($X$, $Y$, or $Z$).
A single shot can simultaneously estimate multiple Pauli operators as long as their non-identity terms match the chosen basis on each qubit.
However, because many Pauli terms in both $H$ and $H^2$ do not commute,
it is important to develop a measurement strategy that estimates these two quantities sufficiently accurately using a limited budget of $M$ shots~\cite{hu2023classical,bertoni2024shallow,wu2026contractive}.
To optimize the allocation of the measurement budget, we employ DS~\cite{huang2021efficient}, which greedily determines the measurement bases shot by shot to minimize an upper bound on the probability that the estimation error exceeds a given accuracy $\epsilon$.
These measurement bases are optimized separately for the constituent terms of $H$ and $H^2$ (algorithmic details in Appendix~\ref{app:derandomized_shadows}).

To benchmark this method in generic many-body states, we evaluate observables on thermal pure quantum (TPQ) states~\cite{sugiura2013canonical}, $|\psi_\beta\rangle\propto e^{-\beta H/2}|\mathcal R\rangle$, where $|\mathcal R\rangle$ is a Haar-random pure state and $\beta$ is the inverse temperature.
Such states capture the typical properties of the system at a specified energy, providing a more representative testbed for evaluating measurement performance than simple product states. Moreover, our numerical results in Appendix~\ref{app:rmse_TPQ_vs_quench} suggest that TPQ states can provide an approximate estimate of measurement fluctuations during post-quench dynamics.

We examine the performance of the DS protocol in three aspects. First, we characterize the statistical fluctuations of finite-shot measurements. For a fixed quantum state and measurement budget, we repeat the DS protocol over independent trials to obtain the distributions of the estimated energy density $\mathcal{E}$ and energy variance density $\delta\mathcal{E}^2$. To compare their statistical fluctuations, we normalize the estimators by subtracting their respective means and dividing by their standard deviations. As shown in Fig.~\ref{fig:shadow_gaussian}, the resulting histograms closely follow the standard normal distribution $\mathcal{N}(0,1)$. This agreement is further supported by the Quantile-Quantile (Q-Q) plots, which compare the observed quantiles with those expected from a Gaussian distribution. These results support approximating finite-shot measurement fluctuations as Gaussian noise, providing the statistical basis for the Bayesian inference introduced below. In the following, we use the root-mean-square error (RMSE) to quantify the estimation accuracy of the DS protocol.

\begin{figure}[t]
    \centering
    \includegraphics[width=0.48\textwidth]{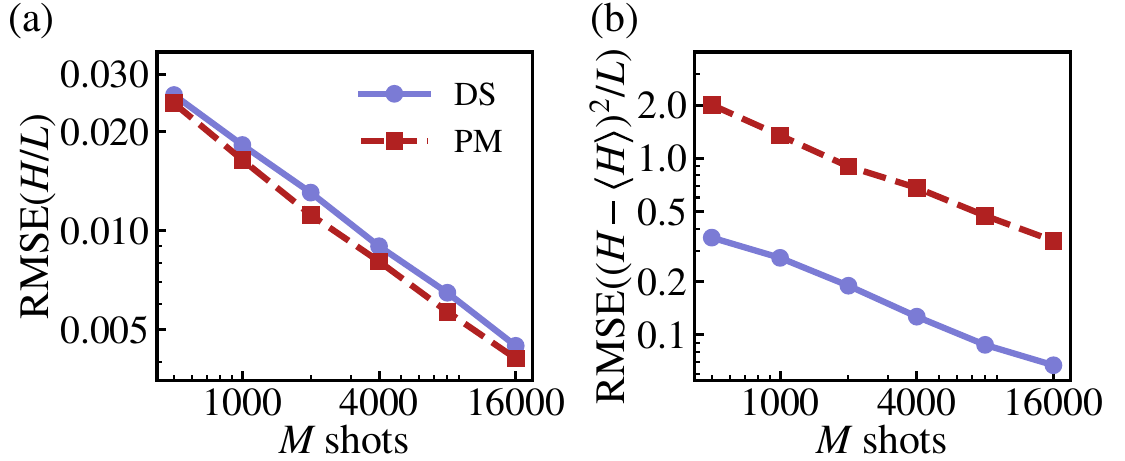}
    \caption{Estimation accuracy of Derandomized Classical Shadows (DS) and projective measurement (PM) as a function of the measurement-shot count $M$.
    Panels (a) and (b) show the root-mean-square error (RMSE) of the energy density $\mathcal{E}$ and the energy variance density $\delta\mathcal{E}^2$, respectively. DS and PM have comparable accuracy for the energy density, whereas DS gives a lower RMSE for the energy variance density.
    The simulations use $L=18$, $J_z=1$, $h_x=1$, and $h_z=2$. The thermal pure quantum (TPQ) state is matched to the energy of the all-spins-down state. The DS setting satisfies $M\epsilon^2=200$, and each data point is obtained from $400$ independent trials (each of $M$ shots) on the same TPQ state.}
    \label{fig:DS_vs_PM}
\end{figure}

Then we compare DS with a projective-measurement (PM) baseline across different numbers of measurement shots $M$ using RMSE.
As an intuitive strategy, PM simply allocates the measurement budget for the required Pauli bases without optimization.
To estimate $\mathcal{E}$, since the target Hamiltonian $H$ only involves purely $Z$ or $X$ operators (see Eq.~\eqref{eq:Hamiltonian}), one can split the $M$ shots equally between the all-$Z$ and the all-$X$ measurement bases to estimate the expectation value of $H_Z$ and $H_X$.
Estimating $\delta\mathcal{E}^2$ additionally involves terms that are products of both $Z$ and $X$ operators, and hence
we equally split the measurement bases into three parts: the all-$Z$ basis, the all-$X$ basis, and the basis involving one qubit in $X$ with the remaining $L-1$ qubits in $Z$.

As shown in Fig.~\ref{fig:DS_vs_PM}, the RMSE of both protocols decreases with the same scaling in the number of measurement shots $M$.
At a fixed shot count $M$, the two protocols achieve comparable accuracy in estimating the energy density.
For the energy variance density, however, DS reduces the RMSE by a factor of approximately $5$ compared with PM, corresponding to a $25$-fold reduction in the required shot count at fixed accuracy. 
By greedily selecting bases, DS allocates more shots to terms dominating the estimation error, whereas the fixed basis allocation of PM is less efficient.

\begin{figure}[t]
    \centering
    \includegraphics[width=0.48\textwidth]{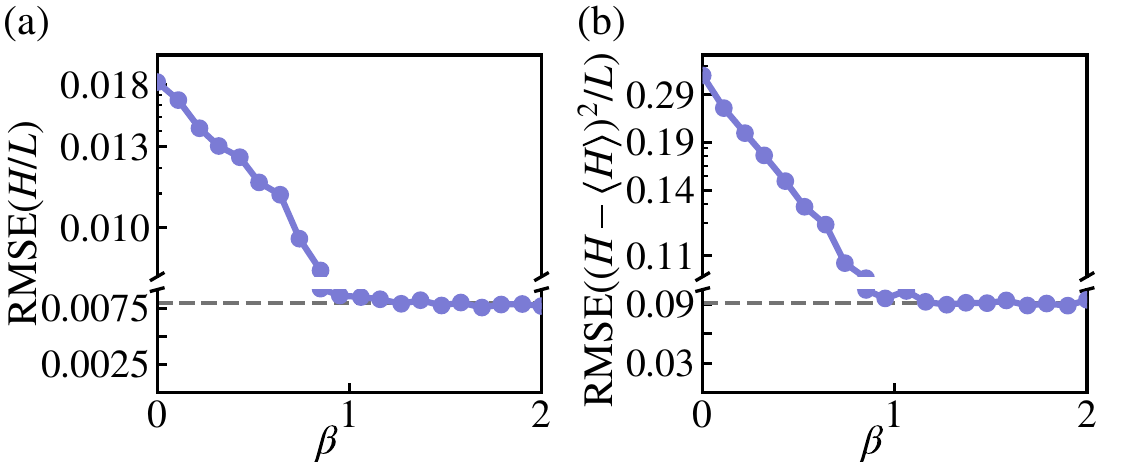}
    \caption{Derandomized Classical Shadows (DS) estimation accuracy for thermal pure quantum (TPQ) states at different inverse temperatures $\beta$.
    Panels (a) and (b) show the root-mean-square error (RMSE) of the energy density $\mathcal{E}$ and the energy variance density $\delta\mathcal{E}^2$, respectively.
    In the parameter range considered, the RMSE decreases as $\beta$ increases and approaches a non-zero shot-noise plateau. We use a log (linear) scale along the $y$-axis above (below) the gray dashed line.
    The simulations use $L=18$, $J_z=1$, $h_x=1$, and $h_z=2$, with $\epsilon^2=0.1$ in the DS selection bound. For each value of $\beta$, the RMSE is obtained on a single thermal pure quantum (TPQ) state from $800$ independent trials, each consisting of $M=2000$ shots.}
    \label{fig:tpq_temperature}
\end{figure}

Furthermore, Fig.~\ref{fig:tpq_temperature} evaluates the estimation error across different inverse temperatures $\beta$.
For larger $\beta$, thermal fluctuations in TPQ states are generally suppressed.
As shown in Fig.~\ref{fig:tpq_temperature} (a log scale above the gray dashed line is used),
for both conserved quantities, the RMSE decreases approximately exponentially as $\beta$ increases, until it saturates at a non-zero plateau when the state is sufficiently close to the ground state of the system.
This plateau remains finite due to quantum fluctuations since the ground state is not a simultaneous eigenstate of the individual non-commuting Pauli terms measured in each shot.
Therefore, on real quantum devices, one can exploit this feature to implement the ADA-Trotter algorithm with a reduced measurement cost when simulating dynamics initialized at low and intermediate temperatures.

\subsection{Bayesian Optimization}
\label{sec:bayesian_opt}

Having established an efficient measurement strategy for conserved quantities, we now introduce a BO framework~\cite{shahriari2016taking,sauvage2020optimal,nicoli2024physics} to determine the adaptive Trotter step size, as summarized in Algorithm~\ref{alg:BO}. Starting from noisy measurements of the energy density $\mathcal{E}(\delta t)$ at a few sampled step sizes, BO constructs a probabilistic model that predicts both the energy profile and its uncertainty. Guided by these predictions, BO iteratively selects additional sampling points, balancing the exploration of uncertain regions with the identification of threshold-crossing points where the energy density crosses its prescribed error bounds. This targeted sampling avoids the costly reconstruction of the entire profile. Once the admissible step-size intervals are identified, we selectively evaluate the energy variance to determine the largest step size satisfying both conservation-law constraints.

\begin{figure*}[t]
    \centering
    \includegraphics[width=\textwidth]{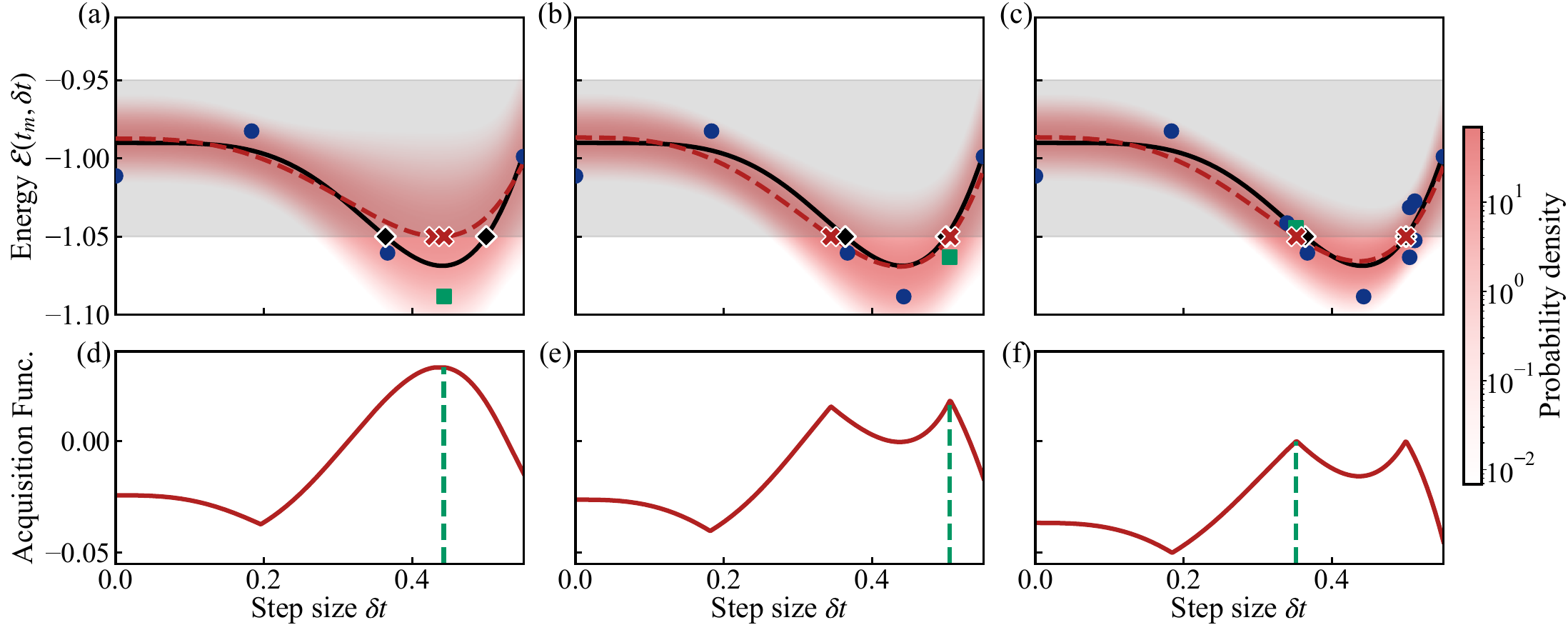}
    \caption{Three representative stages of the Bayesian Optimization procedure for locating the threshold-crossing points at $t_m = 0.29$, shown at $4$ initial uniform sampling points, and after $1$ and $6$ BO iterations ($5$ and $10$ total sampling points) over $\delta t \in [0, \delta t_{\max}]$ ($\delta t_{\max} = 0.55$).
    Top panels (a)--(c) display the energy density profile $\mathcal{E}(t_m{=}0.29, \delta t)$ as a function of the candidate step size $\delta t$ (solid black lines).
    The gray shaded region indicates the prescribed error bounds $[\mathcal{E}_0 {-} d_{\mathcal{E}}, \mathcal{E}_0 {+} d_{\mathcal{E}}]$, with initial energy density $\mathcal{E}_0 = -1$ and tolerance $d_{\mathcal{E}} = 0.05$.
    The dashed red line represents the expected profile $\mu(\delta t)$ of the probabilistic model inferred from noisy finite-shot measurements (blue circles).
    The red shaded colormap shows the corresponding predictive probability density, where redder shades indicate higher probability density and thus a broader vertical spread reflects larger estimation uncertainty.
    Black diamonds and red crosses mark the exact and estimated threshold-crossing points, respectively, while the green squares in (a, b) indicate the next sampling points.
    Lower panels (d)--(f) show the corresponding Straddle acquisition function $A(\delta t)$ (solid red line), whose maxima [vertical dashed green lines in (d)--(f)] guide the next sampling points.
    As the iterations proceed, the exploration weight $\alpha$ linearly decreases from $2$ to $0$, focusing subsequent sampling points onto the estimated crossing points.
    In panel (f), $A(\delta t)$ develops two sharp peaks at the two estimated crossing points ($\delta t \approx 0.352$ and $0.500$).
    With only $10$ sampling points, the probabilistic model determines the admissible step-size intervals without requiring dense sampling over a large range of $\delta t$.
    An animation of the full BO procedure is available in the Supplemental Material~\cite{SM}.}
    \label{fig:fig_BO}
\end{figure*}

Specifically, for a given state $|\psi_{t_m}\rangle$, we construct an initial dataset $\mathcal{D}_0 = \{(\tilde{\delta t}_i, \tilde{\mathcal{E}}_i)\}_{i=1}^{N_0}$, where each pair $(\tilde{\delta t}_i, \tilde{\mathcal{E}}_i)$ consists of a sampled step size $\tilde{\delta t}_i$ and its measured energy density $\tilde{\mathcal{E}}_i$.
These $N_0$ initial step sizes are uniformly chosen across the interval $[0, \delta t_{\max}]$.
In a real experiment, the values $\tilde{\mathcal{E}}_i$ can be obtained via the DS protocol, whereas in our simulations, for numerical efficiency, we generate them by adding Gaussian noise to their exact expectation values.
We then adopt the polynomial model $\mathcal{E}^*(\delta t) = \sum_{p=0,3,4,5} \tilde{a}_p \delta t^p$ ($p=1,2$ terms vanish for the second-order Trotter decomposition, and higher orders are negligible over the step-size range considered),
with the coefficients $\tilde{a}_p$ following a posterior probability distribution inferred from the sampled points in $\mathcal{D}_0$, to predict the expected profile $\mu(\delta t)$ and its standard deviation $\sigma(\delta t)$.
Without this polynomial structure as a prior, one would have to consider all possible functional forms, making the inference much less efficient (see Appendix~\ref{app:BO_details} for BO details and a comparison without this prior).

Based on the predicted $\mu(\delta t)$ and $\sigma(\delta t)$, we perform the first BO update by selecting the next step size to measure.
Specifically, we employ the two-boundary Straddle acquisition function~\cite{bryan2005active},
\begin{equation}
A(\delta t) = - \min \left( d_-(\delta t), \, d_+(\delta t) \right) + \alpha \sigma(\delta t),
\label{eq:straddle_acq}
\end{equation}
with $d_\pm(\delta t) = |\mu(\delta t) - (\mathcal{E}_0 \pm d_{\mathcal{E}})|$ and weight $\alpha \ge 0$, to determine the next sampling step size as $\tilde{\delta t}_{N_0 + 1} = \arg\max_{\delta t} A(\delta t)$.
Here, the first term increases as $\mu(\delta t)$ approaches either error bound, driving sampling toward the suspected crossing points, while the second term favors regions with large uncertainty $\sigma(\delta t)$ to avoid overlooking other potential crossings.
By combining both terms and maximizing $A(\delta t)$, we effectively target the threshold-crossing points.
After measuring $\tilde{\mathcal{E}}_{N_0+1}$ at $\tilde{\delta t}_{N_0+1}$, we update the dataset from $\mathcal{D}_{0}$ to $\mathcal{D}_{1}$ by appending the newly sampled point $(\tilde{\delta t}_{N_0+1}, \tilde{\mathcal{E}}_{N_0+1})$.

We repeat this update process for $N_{\mathrm{iter}}$ BO iterations, where $n = 1, \dots, N_{\mathrm{iter}}$ denotes the iteration step.
In each iteration $n$, we update the dataset from $\mathcal{D}_{n-1}$ to $\mathcal{D}_{n}$ to refine the predictions of $\mu(\delta t)$ and $\sigma(\delta t)$.
Meanwhile, the weight $\alpha$ is reduced from a finite value to $0$ over the iterations to gradually focus the sampling toward the target threshold-crossing step sizes.

As a concrete example, in Fig.~\ref{fig:fig_BO}, we demonstrate these iterative updates over the candidate step-size range $\delta t \in [0, \delta t_{\max}]$ with $\delta t_{\max} = 0.55$ for the evolved state at $t_m = 0.29$ (see the Supplemental Material~\cite{SM} for an animation).
The exact energy profile (solid black line) exits the prescribed error bounds $\mathcal{E}_0 \pm d_{\mathcal{E}}$ at $\delta t \approx 0.364$ and bends back into them at $\delta t \approx 0.500$ (black diamonds), which define the two target threshold-crossing points to be identified.
With $4$ initial noisy sampling points (blue circles) in Fig.~\hyperref[fig:fig_BO]{\ref*{fig:fig_BO}(a)}, the expected profile $\mu(\delta t)$ (dashed red line) barely touches the lower error bound and fails to accurately locate the target crossing points (black diamonds).
Meanwhile, the inferred model exhibits noticeable uncertainty, as visualized by the red shaded colormap representing the predictive probability density, where a broader vertical spread reflects a larger estimation uncertainty.

Figure~\hyperref[fig:fig_BO]{\ref*{fig:fig_BO}(d)} shows the corresponding acquisition function $A(\delta t)$, whose maximum selects the next ($5$th) sampling step size (dashed green line) in a region where the estimation uncertainty is large, indicating that BO prefers exploring uncertain regions at the beginning.
The resulting measurement is also marked by the green square in Fig.~\hyperref[fig:fig_BO]{\ref*{fig:fig_BO}(a)}.

Following this update, Figs.~\hyperref[fig:fig_BO]{\ref*{fig:fig_BO}(b, e)} and \hyperref[fig:fig_BO]{\ref*{fig:fig_BO}(c, f)} display the results after $1$ and $6$ BO iterations, respectively.
In Fig.~\hyperref[fig:fig_BO]{\ref*{fig:fig_BO}(b)}, including this $5$th data point suppresses the surrounding uncertain region (red shade) and allows the updated $\mu(\delta t)$ to yield estimates of the crossing points (red crosses).
Over subsequent iterations, the predictive uncertainty continues to decrease (narrowing red shade), while decreasing $\alpha$ concentrates the sampling points near the exact crossing points.
Consequently, as shown in Fig.~\hyperref[fig:fig_BO]{\ref*{fig:fig_BO}(c)}, the expected profile $\mu(\delta t)$ reliably determines the admissible step-size intervals $|\mu(\delta t) - \mathcal{E}_0| \le d_{\mathcal{E}}$ as $[0, 0.352]$ and $[0.500, 0.55]$, validating our iterative strategy.

\begin{algorithm}[H]
\caption{Bayesian Optimization for adaptive Trotter step size}
\label{alg:BO}
\begin{algorithmic}[1]
\Statex \textbf{Input:} Initial dataset $\mathcal{D}_0 = \{ (\tilde{\delta t}_i, \tilde{\mathcal{E}}_i) \}_{i=1}^{N_0}$, iterations $N_{\mathrm{iter}}$, error bounds $d_{\mathcal{E}}, d_{\delta\mathcal{E}^2}$
\Statex \textbf{Output:} Adaptive step size $\delta t_{m+1}$
\Statex
\State Infer expected energy profile $\mu(\delta t)$ and its standard deviation $\sigma(\delta t)$ from $\mathcal{D}_0$
\For{$n = 1$ \textbf{to} $N_{\mathrm{iter}}$}
    \State Select sampling step size $\tilde{\delta t}_{N_0+n} = \arg\max_{\delta t} A(\delta t)$
    \State Measure energy density $\tilde{\mathcal{E}}_{N_0+n}$ at $\tilde{\delta t}_{N_0+n}$ via DS
    \State Update dataset $\mathcal{D}_{n} = \mathcal{D}_{n-1} \cup \{(\tilde{\delta t}_{N_0+n}, \tilde{\mathcal{E}}_{N_0+n})\}$
    \State Update $\mu(\delta t)$ and $\sigma(\delta t)$ from $\mathcal{D}_{n}$
\EndFor
\State Identify admissible intervals with $|\mu(\delta t) - \mathcal{E}_0| \le d_{\mathcal{E}}$
\State Validate candidates against $|\delta\mathcal{E}^2(\delta t) - \delta\mathcal{E}_0^2| \le d_{\delta\mathcal{E}^2}$ to output $\delta t_{m+1}$
\end{algorithmic}
\end{algorithm}

Because estimating $\delta\mathcal{E}^2$ requires measuring $H^2$ and demands far more shots than measuring $H$, we avoid running BO on the variance profile.
Instead, we extract a few discrete candidate step sizes from the admissible step-size intervals and evaluate their energy variance density $\delta\mathcal{E}^2$ (see Appendix~\ref{app:BO_energy_and_discrete_variance} for the candidate selection).
The largest candidate satisfying $|\delta\mathcal{E}^2(\delta t) - \delta\mathcal{E}_0^2| \le d_{\delta\mathcal{E}^2}$ is accepted as $\delta t_{m+1}$, or a minimum step size $\delta t_{\min}$ is used if all candidates fail.

\begin{figure}[t]
    \centering
    \includegraphics[width=0.48\textwidth]{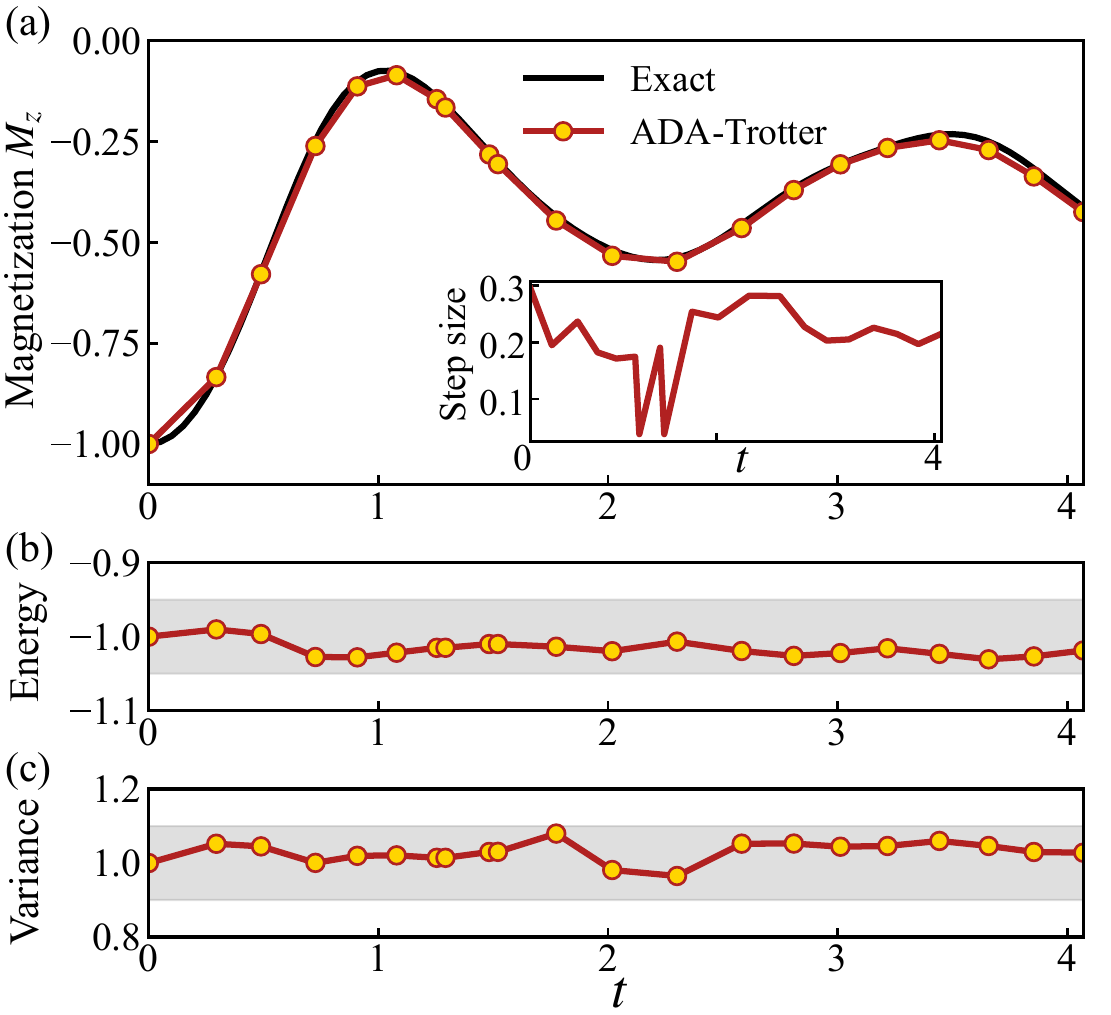}
    \caption{Performance of the ADA-Trotter algorithm under finite-shot measurement noise, utilizing Bayesian Optimization (BO).
    (a) Time evolution of the intensive magnetization $M_z = L^{-1} \sum_{j=1}^L \langle \sigma_j^z \rangle$. The adaptive approach (yellow circles) accurately tracks the exact dynamics (black solid line) in the presence of measurement noise. The inset shows the adaptive step sizes over 20 evolution steps. (b) Energy density $\mathcal{E}$ and (c) energy variance density $\delta\mathcal{E}^2$ as functions of time. 
    The deviations of these conserved quantities are constrained within the prescribed error bounds $d_{\mathcal{E}} = 0.05$ and $d_{\delta\mathcal{E}^2} = 0.1$ (shaded regions).
    Simulation parameters: quantum Ising chain with $J_z = 1$, $h_x = 1$, $h_z = 2$, system size $L = 18$, and an initial state fully polarized in the negative $z$-direction. The finite-shot measurement noise is modeled via a Gaussian distribution, with the noise variance calibrated to an equivalent of ${\sim}7.5 \times 10^4$ measurement shots per step.
    At fixed accuracy, BO reduces the measurement budget for locating the threshold-crossing points of the energy profile by ${\sim}14\times$ on average compared with direct polynomial fitting, whereas DS reduces the required shot count per evaluation of the energy variance density $\delta\mathcal{E}^2$ by ${\sim}25\times$ compared with the PM baseline.} 
    \label{fig:fig_ADA_Trotter}
\end{figure}

We finally test this complete procedure in the adaptive time evolution shown in Fig.~\ref{fig:fig_ADA_Trotter}, where finite-shot DS measurements are simulated with Gaussian noise.
Over the $20$ evolution steps, determining the adaptive step-size sequence requires an average of ${\sim}7.5 \times 10^4$ shots per step (see Appendix~\ref{app:BO_energy_and_discrete_variance} for measurement budget details).
For comparison, at fixed accuracy, BO reduces the measurement budget for locating the threshold-crossing points of the energy profile by an average factor of ${\sim}14$ (from ${\sim}1.7 \times 10^5$ to $1.22 \times 10^4$ shots per step) compared with direct polynomial fitting (see details of this estimation in Appendix~\ref{app:BO_vs_PF}),
and DS reduces the required shot count per evaluation of the energy variance density $\delta\mathcal{E}^2$ by roughly a factor of $25$ (from ${\sim}7.5 \times 10^5$ to $3\times 10^4$ shots) compared with the PM baseline (Sec.~\ref{sec:Derandomized_shadows}).
On superconducting quantum processors with a conservative sampling rate of $2\text{ kHz}$~\cite{kim2023evidence}, this budget takes ${\sim}38\text{ s}$ per step (around $12.5\text{ min}$ in total), with the potential to be further shortened by faster qubit reset~\cite{magnard2018fast,ding2025multi}.
Note that for the state $|\psi_{t_{m}}\rangle$, the adaptive step size $\delta t_{m+1}$ only needs to be determined once; it is then applied to evolve the system to $|\psi_{t_{m+1}}\rangle$ and reused in all subsequent evolution steps and observable measurements.

Our method reliably determines the adaptive step-size sequence [inset of Fig.~\hyperref[fig:fig_ADA_Trotter]{\ref*{fig:fig_ADA_Trotter}(a)}].
Evolving the system with these selected step sizes keeps both $\mathcal{E}$ and $\delta\mathcal{E}^2$ within the prescribed error bounds $d_{\mathcal{E}}$ and $d_{\delta\mathcal{E}^2}$ [Figs.~\hyperref[fig:fig_ADA_Trotter]{\ref*{fig:fig_ADA_Trotter}(b, c)}]. Consequently, the magnetization $M_z$ also closely tracks the exact dynamics [Fig.~\hyperref[fig:fig_ADA_Trotter]{\ref*{fig:fig_ADA_Trotter}(a)}].

\section{Discussion}
\label{sec:Discussion}

In this work, we developed an efficient measurement strategy for implementing the ADA-Trotter algorithm on quantum hardware.
In this algorithm, the adaptive step sizes are determined at each step by bounding the deviations of conserved quantities over their short-time dynamical profiles, which are probed through repeated measurements.
Our measurement scheme incorporates both Derandomized Classical Shadows and a Bayesian Optimization framework to substantially reduce the measurement budget. 
Moreover, this framework is robust against measurement errors on quantum hardware, whose effects can be directly incorporated into the Gaussian noise model of BO.

The measurement efficiency of our strategy can be improved in two ways.
First, when we simulate generic non-integrable systems, local thermalization occurs and hence the polynomial expansion coefficients gradually saturate as time evolves.
Therefore, using the posterior coefficients from one step as the prior for the next can further reduce the number of sampling points required.
Second, our approach can be complemented by a recent reinforcement learning protocol~\cite{shi2026reinforcement,bukov2026reinforcement}. It further reduces on-device measurement overhead by pretraining noise-robust, self-correcting policies on classical computers and transferring them to larger quantum processors, where each step size can be selected efficiently without probing the energy profile.

Our strategy can be readily extended to other adaptive Trotterization algorithms that adjust step sizes by monitoring error indicators~\cite{zhao2024adaptive, ikeda2024measuring, zhang2023lowdepth, zhao2025entanglement}.
In particular, our framework naturally generalizes beyond energy and its variance to the characterization of error profiles associated with other conserved quantities.
More broadly, this framework is useful whenever adaptive control is required on a quantum device, such as in the quantum approximate optimization algorithm~\cite{farhi2014quantum,blekos2024review,shaydulin2024evidence}, where variational or control parameters~\cite{cerezo2021variational,larocca2025barren,duncan2025taming} are iteratively updated based on noisy cost functions.

\textit{Acknowledgments.---}
This work is supported 
by Quantum Science and Technology-National Science and Technology Major Project
(No. 2024ZD0301800) and
by the National Natural Science
Foundation of China (Grant No. 12474214), and by High-performance Computing Platform of Peking University.
M.B. was funded by the European Union (ERC, QuSimCtrl, 101113633). Views and opinions expressed are, however, those of the authors only and do not necessarily reflect those of the European Union or the European Research Council Executive Agency.
Neither the European Union nor the granting authority can be held responsible for them.
This work was in part supported by the Deutsche Forschungsgemeinschaft under grant FOR 5919 (project-id 550495627).

\appendix

\section{Algorithmic Details of Derandomized Classical Shadows}
\label{app:derandomized_shadows}
In this Appendix, we provide the algorithmic details of the Derandomized Classical Shadows (DS) protocol~\cite{huang2021efficient} and the projective-measurement (PM) baseline used in the main text.

Consider an arbitrary multi-qubit observable $\hat{O}$ decomposed into a linear combination of $N_{\hat{O}}$ Pauli terms:
\begin{equation}
\hat{O} = \sum_{\ell=1}^{N_{\hat{O}}} \alpha_\ell \hat{o}_\ell, \qquad \hat{o}_\ell = \sigma_1^{(\ell)} \otimes \sigma_2^{(\ell)} \otimes \cdots \otimes \sigma_L^{(\ell)},
\label{eq:pauli_decomposition}
\end{equation}
where $\sigma_i^{(\ell)} \in \{I, \sigma^x, \sigma^y, \sigma^z\}$ acts on qubit $i$, and $\alpha_\ell \in \mathbb{R}$ are non-zero coefficients.

On quantum hardware, each experimental shot measures individual qubits in local Pauli bases ($X$, $Y$, or $Z$). For the $k$th measurement shot ($k=1,\ldots,M$), the measurement basis is denoted by $\mathbf{p}_k = [p_1^{(k)}, p_2^{(k)}, \ldots, p_L^{(k)}]$, with $p_i^{(k)} \in \{X, Y, Z\}$. Over a budget of $M$ shots, the full measurement scheme forms the basis matrix
\begin{equation}
\mathcal{P} = [\mathbf{p}_1, \mathbf{p}_2, \ldots, \mathbf{p}_M] \in \{X, Y, Z\}^{L \times M}.
\label{eq:measurement_matrix}
\end{equation}
A Pauli term $\hat{o}_\ell$ is compatible with a measurement basis $\mathbf{p}_k$ (denoted $\hat{o}_\ell \triangleright \mathbf{p}_k$) if every non-identity Pauli operator in $\hat{o}_\ell$ matches the chosen basis on the corresponding qubit in $\mathbf{p}_k$. Using all compatible shots, an unbiased estimator for each individual Pauli term $\hat{o}_\ell$ is given by
\begin{equation}
\omega(\rho, \hat{o}_\ell; \mathcal{P}) = \frac{1}{h(\hat{o}_\ell; \mathcal{P})} \sum_{k:\hat{o}_\ell \triangleright \mathbf{p}_k} \prod_{i:\sigma_i^{(\ell)} \neq I} q_i^{(k)},
\label{eq:shadow_estimator}
\end{equation}
where $q_i^{(k)} \in \{\pm 1\}$ is the single-shot readout of qubit $i$, and $h(\hat{o}_\ell; \mathcal{P})$ counts the total number of compatible shots in $\mathcal{P}$. By linearity, the full observable estimator is $\Omega(\rho, \hat{O}; \mathcal{P}) = \sum_{\ell=1}^{N_{\hat{O}}} \alpha_\ell \omega(\rho, \hat{o}_\ell; \mathcal{P})$, which satisfies $\mathbb{E}[\Omega(\rho, \hat{O}; \mathcal{P})] = \Tr(\rho\hat{O})$.

To quantify the estimation accuracy, one can derive an upper bound on the probability that any weighted Pauli-term error $|\alpha_\ell|\,|\omega(\rho, \hat{o}_\ell; \mathcal{P}) - \Tr(\rho\hat{o}_\ell)|$ exceeds a given accuracy $\epsilon$. For each individual Pauli term $\hat{o}_\ell$, its estimator is an empirical average of $h(\hat{o}_\ell; \mathcal{P})$ independent random signs.
By Hoeffding's inequality, the probability that an individual estimator deviates by more than a threshold $\epsilon_\ell > 0$ is bounded by
\begin{equation}
\mathrm{Pr} \left( |\omega(\rho, \hat{o}_\ell; \mathcal{P}) - \Tr(\rho\hat{o}_\ell)| \geq \epsilon_\ell \right) \leq 2 \exp \left( -\frac{\epsilon_\ell^2 h(\hat{o}_\ell; \mathcal{P})}{2} \right).
\end{equation}
For the linear combination $\hat{O} = \sum_{\ell=1}^{N_{\hat{O}}} \alpha_\ell \hat{o}_\ell$, setting $\epsilon_\ell = \epsilon / |\alpha_\ell|$ and applying Boole's inequality (the union bound) over all $N_{\hat{O}}$ Pauli terms yields
\begin{align}
& \mathrm{Pr} \left( \max_{\ell} |\alpha_\ell|\,|\omega(\rho, \hat{o}_\ell; \mathcal{P}) - \Tr(\rho\hat{o}_\ell)| \geq \epsilon \right) \nonumber \\
&\quad \leq \sum_{\ell=1}^{N_{\hat{O}}} \mathrm{Pr} \left( |\omega(\rho, \hat{o}_\ell; \mathcal{P}) - \Tr(\rho\hat{o}_\ell)| \geq \frac{\epsilon}{|\alpha_\ell|} \right) \nonumber \\
&\quad \leq 2 \sum_{\ell=1}^{N_{\hat{O}}} \exp \left( -\frac{\epsilon^2 h(\hat{o}_\ell; \mathcal{P})}{2 \alpha_\ell^2} \right) \equiv C(\hat{O}; \mathcal{P}).
\label{eq:shadow_probability}
\end{align}
By the triangle inequality, $|\Omega(\rho, \hat{O}; \mathcal{P}) - \Tr(\rho\hat{O})| \leq \sum_{\ell=1}^{N_{\hat{O}}} |\alpha_\ell|\,|\omega(\rho, \hat{o}_\ell; \mathcal{P}) - \Tr(\rho\hat{o}_\ell)|$, so Eq.~\eqref{eq:shadow_probability} also bounds the probability that the total estimation error exceeds $N_{\hat{O}} \epsilon$.
This DS selection bound $C(\hat{O}; \mathcal{P})$ reveals that Pauli terms with larger coefficients $|\alpha_\ell|$ exhibit a much slower exponential decay in error probability, thus requiring more compatible measurement shots $h(\hat{o}_\ell; \mathcal{P})$.

Driven by this bound, the DS protocol deterministically constructs the basis matrix $\mathcal{P}$ entry by entry to greedily minimize $C(\hat{O}; \mathcal{P})$. Starting from an unassigned $L \times M$ grid, the algorithm iterates over each shot $k \in \{1,\ldots,M\}$ and each qubit $i \in \{1,\ldots,L\}$.
At each step, for each candidate Pauli basis $W \in \{X, Y, Z\}$, it evaluates the conditional expectation of $C(\hat{O}; \mathcal{P})$ over all remaining unassigned entries,
\begin{equation}
p_i^{(k)}
=\underset{W \in \{X,Y,Z\}}{\arg\min}\;\mathbb{E}_{\mathcal{P}}\left[ C(\hat{O};\mathcal{P})\;\middle|\;p_i^{(k)} = W,\,\mathcal{P}_{\text{fixed}}
\right],
\end{equation}
where $\mathcal{P}_{\text{fixed}}$ denotes the already assigned measurement bases. Because unassigned bases are statistically independent, this conditional expectation can be evaluated analytically in $\mathcal{O}(L)$ time per assignment.
This greedy procedure systematically allocates more measurement shots to the Pauli terms dominating the estimation error.

Specifically, when applying the DS protocol, we optimize the basis matrix $\mathcal{P}$ separately for the constituent terms of $H$ and $H^2$ by minimizing $C(H; \mathcal{P})$ for the energy density $\mathcal{E}$ and $C(H^2; \mathcal{P})$ for the energy variance density $\delta\mathcal{E}^2$.

For comparison, the PM baseline simply allocates the measurement budget of $M$ shots for the required Pauli bases without optimization.
Taking a five-qubit chain ($L = 5$) as an example, to estimate $\mathcal{E}$, the $M$ shots are split equally ($M/2$ each) between the all-$Z$ basis $[Z, Z, Z, Z, Z]$ and the all-$X$ basis $[X, X, X, X, X]$ to evaluate $H_Z$ and $H_X$, respectively.
For variance estimation, evaluating $H^2$ additionally involves cross terms between $H_Z$ and $H_X$.
Accordingly, the $M$ shots are divided into three equal parts: $M/3$ shots in $[Z, Z, Z, Z, Z]$ for $H_Z^2$, $M/3$ shots in $[X, X, X, X, X]$ for $H_X^2$, and $M/3$ shots for the cross terms.
Here, this last third is split equally ($M/15$ shots each) among the five bases involving one qubit in $X$ and the rest in $Z$: $[X, Z, Z, Z, Z]$, $[Z, X, Z, Z, Z]$, $\ldots$, $[Z, Z, Z, Z, X]$.

\section{Implementation Details of Bayesian Optimization}
\label{app:BO_details}

\begin{figure*}[t]
    \centering
    \includegraphics[width=\textwidth]{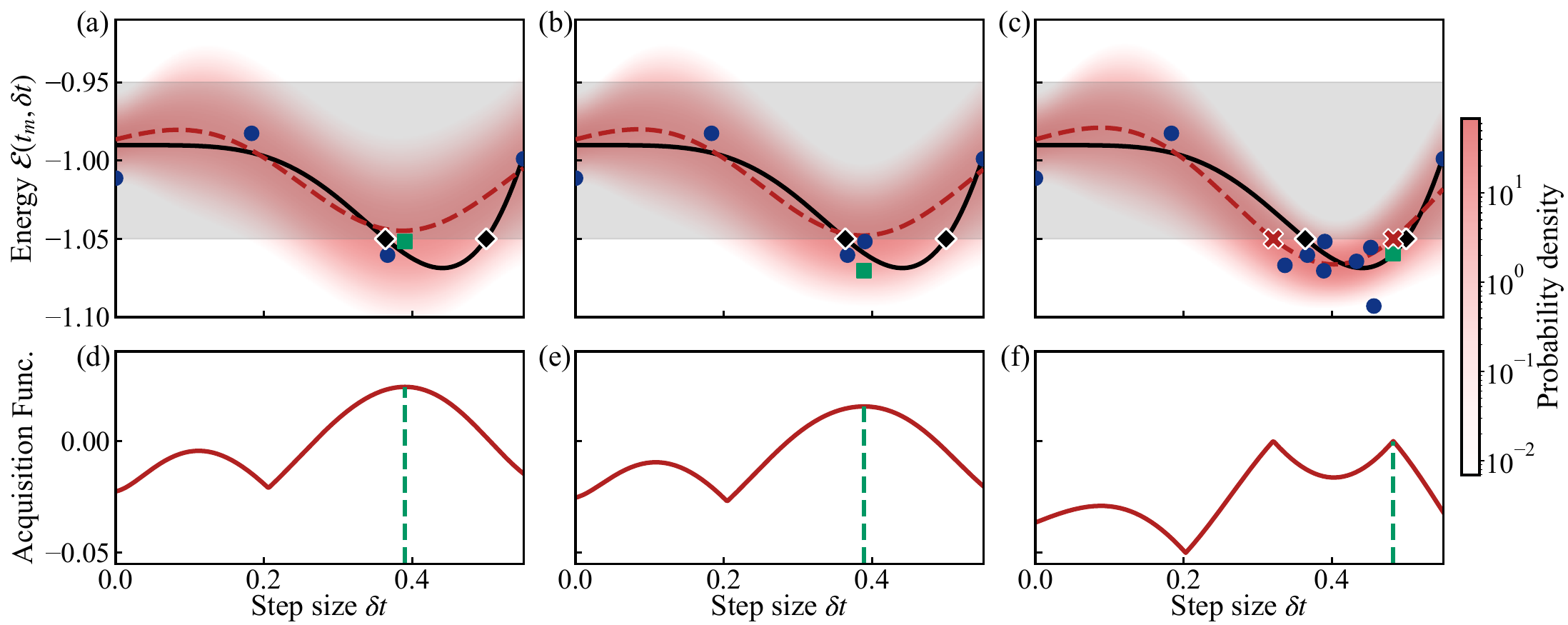}
    \caption{Three representative stages of the Bayesian Optimization procedure without the polynomial prior (using a standard GP with an RBF kernel) at $t_m = 0.29$, shown at $4$ initial uniform sampling points, and after $1$ and $6$ BO iterations ($5$ and $10$ total sampling points) over $\delta t \in [0, \delta t_{\max}]$ ($\delta t_{\max} = 0.55$).
    Top panels (a)--(c) display the energy density profile $\mathcal{E}(t_m{=}0.29, \delta t)$ and lower panels (d)--(f) show the corresponding Straddle acquisition function $A(\delta t)$, following the same simulation parameters and plotting conventions as Fig.~\ref{fig:fig_BO}.
    Without the polynomial structure, the expected profile $\mu(\delta t)$ (dashed red line) deviates noticeably from the exact profile (solid black line).
    Meanwhile, the predictive probability density (red shaded colormap) exhibits a much broader vertical spread than in Fig.~\ref{fig:fig_BO}, reflecting larger estimation uncertainty.
    Consequently, even with $10$ sampling points in panel (c), the inferred model fails to accurately locate the exact threshold-crossing points (black diamonds).}
    \label{fig:fig_BO_no_poly}
\end{figure*}
Here, we present the mathematical formulation and implementation details of the Bayesian Optimization (BO) framework described in Sec.~\ref{sec:bayesian_opt} and Algorithm~\ref{alg:BO}.

\subsection{Polynomial Surrogate Model and Prior Specification}

Motivated by the short-time Magnus expansion in Sec.~\ref{sec:profile}, where the leading Trotter error of the second-order decomposition starts at $\mathcal{O}(\delta t^3)$, we parameterize the surrogate energy profile $\mathcal{E}^*(\delta t)$ as a linear combination of polynomial basis functions:
\begin{equation}
\mathcal{E}^*(\delta t) = \boldsymbol{\phi}(\delta t)^T \mathbf{a}, \qquad \boldsymbol{\phi}(\delta t) = [1, \delta t^3, \delta t^4, \delta t^5]^T,
\label{eq:app_surrogate}
\end{equation}
where $\mathbf{a} = [a_0, a_3, a_4, a_5]^T$ is the coefficient vector. This four-parameter Bayesian linear regression model is mathematically equivalent to a Gaussian process (GP) with a degenerate polynomial kernel, allowing it to capture both the zeroth-order baseline and smooth higher-order trends under measurement noise.

For a given state $|\psi_{t_m}\rangle$, before acquiring measurements, we assign an independent Gaussian prior over the coefficients, $\mathbf{a} \sim \mathcal{N}(\boldsymbol{\mu}_0, \boldsymbol{\Sigma}_0)$, with prior mean $\boldsymbol{\mu}_0 = [\mu_{a_0}, 0, 0, 0]^T$ and diagonal prior covariance matrix $\boldsymbol{\Sigma}_0 = \mathrm{diag}(\sigma_{a_0}^2, \sigma_{a_3}^2, \sigma_{a_4}^2, \sigma_{a_5}^2)$:
\begin{enumerate}
    \item \emph{Zero-step offset $a_0$}: The coefficient $a_0 = \mathcal{E}^*(0)$ corresponds to the energy density of the current state $|\psi_{t_m}\rangle$.
    At the initial time ($m = 0$), we set its prior mean to the initial energy density, $\mu_{a_0} = \mathcal{E}_0$, and its prior standard deviation to $\sigma_{a_0} = \sigma_{\mathcal{E}}$, where $\sigma_{\mathcal{E}}$ denotes the measurement noise level [i.e., the standard deviation of the single-point DS energy estimator, obtained from the RMSE in Fig.~\hyperref[fig:DS_vs_PM]{\ref*{fig:DS_vs_PM}(a)}].
    For subsequent evolution steps ($m \ge 1$), since $|\psi_{t_m}\rangle = U_T(\delta t_m)|\psi_{t_{m-1}}\rangle$, its energy at $\delta t = 0$ is identical to that at the step size $\delta t_m$ selected in the preceding step. We therefore carry forward the energy mean and uncertainty predicted at $\delta t_m$ from the preceding step as $\mu_{a_0}$ and $\sigma_{a_0}$.
    \item \emph{Higher-order coefficients $a_p$ ($p \in \{3, 4, 5\}$)}: Because $\delta t^p$ varies by orders of magnitude for different powers $p$ over $\delta t \in [0, \delta t_{\max}]$, we normalize the step-size coordinate to $u = \delta t / \delta t_{\max} \in [0, 1]$ during numerical inversion and assign each higher-order term $a_p \delta t^p$ an identical prior functional standard deviation $\sigma_{\mathrm{func}} = 0.25$ at $\delta t = \delta t_{\max}$.
    In terms of the unscaled coefficients, this corresponds to setting the prior standard deviation $\sigma_{a_p} = \sigma_{\mathrm{func}} / \delta t_{\max}^p$.
\end{enumerate}

\subsection{Analytical Posterior Update}

Given a dataset of $K$ noisy energy density measurements $\mathcal{D} = \{(\tilde{\delta t}_i, \tilde{\mathcal{E}}_i)\}_{i=1}^K$, the Gaussian fluctuation of finite-shot DS estimators verified in Fig.~\ref{fig:shadow_gaussian} ensures that each measurement outcome follows an independent Gaussian likelihood,
\begin{equation}
P(\tilde{\mathcal{E}}_i \mid \mathbf{a}) = \frac{1}{\sqrt{2\pi \sigma_{\mathcal{E}}^2}} \exp\left( -\frac{[\tilde{\mathcal{E}}_i - \boldsymbol{\phi}(\tilde{\delta t}_i)^T \mathbf{a}]^2}{2\sigma_{\mathcal{E}}^2} \right),
\label{eq:app_likelihood}
\end{equation}
where the measurement noise level $\sigma_{\mathcal{E}}$ is predetermined from the DS estimation RMSE in Fig.~\hyperref[fig:DS_vs_PM]{\ref*{fig:DS_vs_PM}(a)}.
Let $\Phi \in \mathbb{R}^{K \times 4}$ denote the design matrix whose $i$th row is $\boldsymbol{\phi}(\tilde{\delta t}_i)^T$, and let $\mathbf{y} = [\tilde{\mathcal{E}}_1, \dots, \tilde{\mathcal{E}}_K]^T$ denote the vector of observed energies. By Bayes' rule, $P(\mathbf{a} \mid \mathcal{D}) \propto P(\mathbf{a}) \prod_{i=1}^K P(\tilde{\mathcal{E}}_i \mid \mathbf{a})$, the posterior distribution over $\mathbf{a}$ remains Gaussian, $\mathbf{a} \mid \mathcal{D} \sim \mathcal{N}(\boldsymbol{\mu}_{\mathcal{D}}, \boldsymbol{\Sigma}_{\mathcal{D}})$, with closed-form posterior covariance and mean given by
\begin{align}
\boldsymbol{\Sigma}_{\mathcal{D}} &= \left( \boldsymbol{\Sigma}_0^{-1} + \frac{1}{\sigma_{\mathcal{E}}^2} \Phi^T \Phi \right)^{-1}, \label{eq:app_post_cov} \\
\boldsymbol{\mu}_{\mathcal{D}} &= \boldsymbol{\Sigma}_{\mathcal{D}} \left( \boldsymbol{\Sigma}_0^{-1} \boldsymbol{\mu}_0 + \frac{1}{\sigma_{\mathcal{E}}^2} \Phi^T \mathbf{y} \right). \label{eq:app_post_mean}
\end{align}
Consequently, for any candidate step size $\delta t \in [0, \delta t_{\max}]$, the predictive distribution for the latent energy density $\mathcal{E}^*(\delta t)$ is Gaussian, characterized by the expected profile $\mu(\delta t)$ and predictive standard deviation $\sigma(\delta t)$:
\begin{align}
\mu(\delta t) &= \boldsymbol{\phi}(\delta t)^T \boldsymbol{\mu}_{\mathcal{D}}, \label{eq:app_pred_mean} \\
\sigma(\delta t) &= \sqrt{\boldsymbol{\phi}(\delta t)^T \boldsymbol{\Sigma}_{\mathcal{D}} \boldsymbol{\phi}(\delta t)}. \label{eq:app_pred_std}
\end{align}

\subsection{Iterative Process}
\label{app:BO_energy_and_discrete_variance}

At each evolution step, we apply BO to locate the threshold-crossing points of the energy density $\mathcal{E}(\delta t)$.
We initialize $\mathcal{D}_0$ by measuring $\mathcal{E}(\delta t)$ at $N_0 = 4$ uniformly spaced points across $[0, \delta t_{\max}]$ (including a fresh measurement at $\delta t = 0$), and infer the initial $\mu(\delta t)$ and $\sigma(\delta t)$ via Eqs.~\eqref{eq:app_post_cov}--\eqref{eq:app_pred_std}. We then perform $N_{\mathrm{iter}} = 6$ BO iterations (for a total of $10$ energy density measurements). In iteration $n \in \{1, \dots, N_{\mathrm{iter}}\}$, we evaluate the Straddle acquisition function $A(\delta t)$ in Eq.~\eqref{eq:straddle_acq}, with the exploration weight annealed linearly as
\begin{equation}
\alpha_n = 2 \left( 1 - \frac{n - 1}{N_{\mathrm{iter}} - 1} \right).
\end{equation}
The candidate step size maximizing $A(\delta t)$ is selected as $\tilde{\delta t}_{N_0+n}$, measured via DS, and appended to $\mathcal{D}_{n-1}$ to form $\mathcal{D}_n$, from which $\mu(\delta t)$ and $\sigma(\delta t)$ are updated.

To highlight the importance of the polynomial surrogate model in Eq.~\eqref{eq:app_surrogate} for this iterative search, Fig.~\ref{fig:fig_BO_no_poly} shows a comparative example on the same evolved state at $t_m = 0.29$.
Starting from the same initial dataset $\mathcal{D}_0$ and $\delta t = 0$ prior $\mathcal{N}(\mu_{a_0}, \sigma_{a_0}^2)$, we replace the polynomial model with a standard GP using a radial basis function (RBF) kernel $k(\delta t, \delta t') = \sigma_f^2 \exp[-(\delta t - \delta t')^2 / (2\ell^2)]$, with prior standard deviation $\sigma_f = d_{\mathcal{E}} =0.05$ and length scale $\ell = \delta t_{\max}/(N_0 - 1) \approx 0.183$.
Without the polynomial structure, the inferred expected profile $\mu(\delta t)$ (dashed red line) deviates noticeably from the energy profile after $6$ BO iterations. In particular, as the RBF kernel does not encode the physical information that leading Trotter errors start at $\mathcal{O}(\delta t^3)$, $\mu(\delta t)$ indeed exhibits a finite linear slope as $\delta t \to 0$.
Furthermore, because the standard GP searches over a broad class of smooth functions, it yields a much wider predictive uncertainty (red shaded region) across $\delta t$ and fails to locate the true threshold-crossing points.

Once the $N_{\mathrm{iter}}$ BO iterations with the polynomial surrogate are completed, we use the final expected profile $\mu(\delta t)$ to identify the admissible step-size intervals satisfying $|\mu(\delta t) - \mathcal{E}_0| \le d_{\mathcal{E}}$ over $\delta t \in [\delta t_{\min}, \delta t_{\max}]$, where $\delta t_{\min} = 0.038$ is the minimum step-size bound.
Because $\mu(\delta t)$ can cross the error bounds multiple times, this admissible region generally decomposes into one or more disconnected intervals, $\{[\delta t_{\mathrm{start}}^{(j)}, \delta t_{\mathrm{end}}^{(j)}]\}$, where $j = 1, 2, \dots$ indexes each disconnected interval.
From each interval, we include its endpoints $\delta t_{\mathrm{start}}^{(j)}$ and $\delta t_{\mathrm{end}}^{(j)}$ in a discrete candidate set, and additionally include the midpoint $(\delta t_{\mathrm{start}}^{(j)} + \delta t_{\mathrm{end}}^{(j)})/2$ whenever the interval width exceeds $0.05$.
These candidate step sizes are then sorted in descending order and sequentially evaluated for their energy variance density $\delta\mathcal{E}^2$ via DS.
The largest candidate satisfying $|\delta\mathcal{E}^2(\delta t) - \delta\mathcal{E}_0^2| \le d_{\delta\mathcal{E}^2}$ is accepted as $\delta t_{m+1}$; if all candidates fail, the algorithm defaults to $\delta t_{\min}$.

In the simulations presented in Figs.~\ref{fig:fig_BO} and \ref{fig:fig_ADA_Trotter}, each single-point measurement of $\mathcal{E}$ uses $M_{\mathcal{E}} \approx 1220$ DS shots, whereas each evaluation of $\delta\mathcal{E}^2$ uses $M_{\delta\mathcal{E}^2} \approx 30000$ DS shots.
While BO uses a fixed budget of $10$ measurements of $\mathcal{E}$, the number of candidate step sizes evaluated for $\delta\mathcal{E}^2$ varies across evolution steps and noise realizations.
In the specific $20$-step realization shown in Fig.~\ref{fig:fig_ADA_Trotter}, there are $42$ evaluations of $\delta\mathcal{E}^2$ in total, giving an average total measurement budget of ${\sim}7.5 \times 10^4$ shots per step [$(200 \times 1220 + 42 \times 30000)/20 = 75200$].

\section{Additional Numerical Verification}
\label{app:verification}

In this Appendix, we present additional numerical results to supplement the results in the main text.

\begin{figure}[t]
    \centering
    \includegraphics[width=0.48\textwidth]{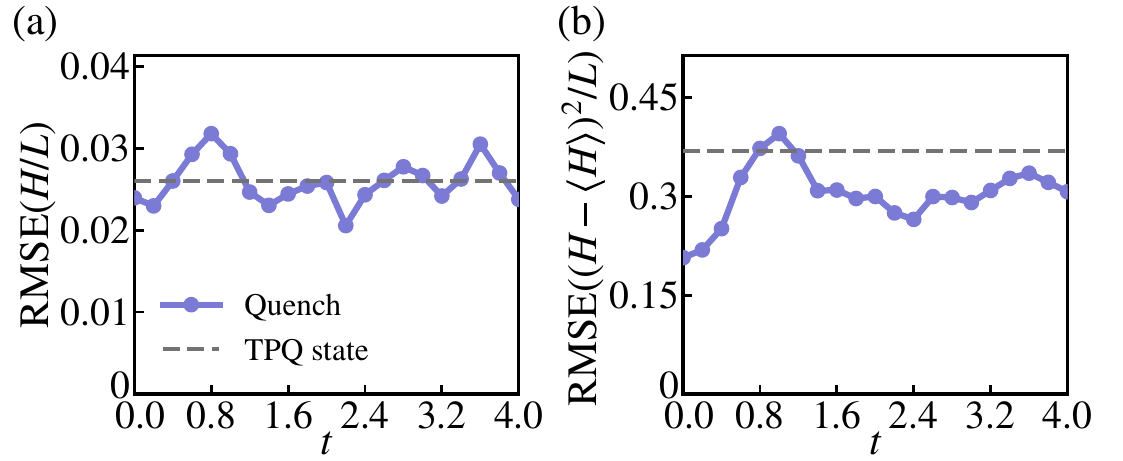}
    \caption{Time dependence of the DS estimation accuracy during quench dynamics compared with the energy-matched TPQ-state result. Panels (a) and (b) show the RMSE of the energy density $\mathcal{E}$ and the energy variance density $\delta\mathcal{E}^2$, respectively, as functions of evolution time $t$ for the time-evolved state $|\psi_t\rangle$ initialized in the all-spins-down state (solid curves with circles). The horizontal gray dashed lines indicate the corresponding RMSE values obtained on a single TPQ state matched to the initial energy. The quench-state RMSE fluctuates around the TPQ result for $\mathcal{E}$. For $\delta\mathcal{E}^2$, the TPQ-state result provides a conservative evaluation of the dominant measurement error. The simulations use $L = 18$, $J_z = 1$, $h_x = 1$, and $h_z = 2$. At each time $t$ and for the TPQ state, the RMSE is obtained from $400$ independent trials, each consisting of $M = 500$ shots with $\epsilon^2 = 0.4$ in the DS selection bound.}
    \label{fig:ds_quench_rmse}
\end{figure}

\begin{figure}[t]
    \centering
    \includegraphics[width=0.48\textwidth]{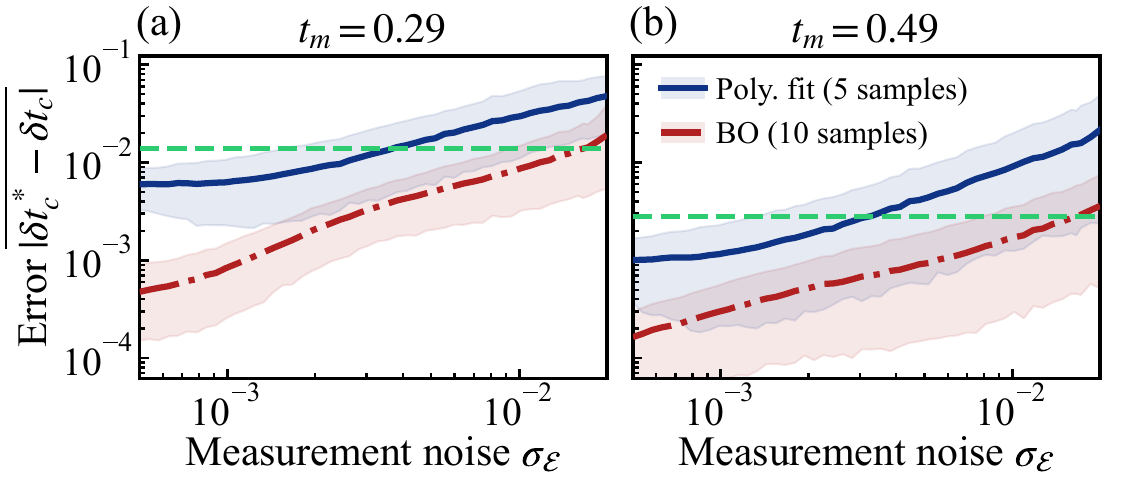}
    \caption{Comparison of Bayesian Optimization and direct polynomial fitting for locating threshold-crossing points as a function of energy measurement noise $\sigma_{\mathcal{E}}$. Panels (a) and (b) show the crossing-point error $\overline{|\delta t_c^* - \delta t_c|}$ for the evolved states $|\psi_{t_m}\rangle$ at $t_m = 0.29$ (two crossings) and $t_m = 0.49$ (one crossing), respectively, where $\delta t_c^*$ and $\delta t_c$ denote the estimated and exact threshold-crossing points and the overline denotes the average over the threshold crossings. The blue solid and red dash-dotted curves represent the mean errors achieved by direct polynomial fitting and BO, respectively, while the shaded regions span the 10th to 90th percentiles of the error across $2000$ independent trials at each $\sigma_{\mathcal{E}}$. The horizontal green dashed lines mark the mean error of BO at the reference noise level $\sigma_{\mathcal{E}} = 0.01657$ used in the main text, illustrating that direct polynomial fitting requires substantially lower measurement noise to reach comparable accuracy. The simulations use $L = 18$, $J_z = 1$, $h_x = 1$, and $h_z = 2$. The system is initialized in an all-spins-down state.}
    \label{fig:bo_vs_poly}
\end{figure}

\subsection{DS Estimation Error During Quench Dynamics}
\label{app:rmse_TPQ_vs_quench}

During quench dynamics, the finite-shot estimation error varies with the evolving quantum state $|\psi_t\rangle$.
Here, we numerically examine how the RMSE of the DS estimators evolves in time and compare it with the TPQ-state result used in Sec.~\ref{sec:Derandomized_shadows}.

Figure~\ref{fig:ds_quench_rmse} shows the time evolution of the DS estimation RMSE over $t \in [0, 4]$ starting from the all-spins-down state, together with the reference values obtained on an energy-matched TPQ state (horizontal gray dashed lines).
For the energy density $\mathcal{E}$ [Fig.~\hyperref[fig:ds_quench_rmse]{\ref*{fig:ds_quench_rmse}(a)}], the RMSE during quench dynamics fluctuates modestly around the TPQ-state value.
For the energy variance density $\delta\mathcal{E}^2$ [Fig.~\hyperref[fig:ds_quench_rmse]{\ref*{fig:ds_quench_rmse}(b)}], the TPQ-state result provides a conservative evaluation of the estimation error.
Since estimating $\delta\mathcal{E}^2$ dominates the overall measurement cost in our adaptive protocol, using TPQ states in the main text therefore yields a conservative estimate of the required shot budget for realistic quench dynamics.

\subsection{Bayesian Optimization versus Direct Polynomial Fitting}
\label{app:BO_vs_PF}

Here, we compare the measurement efficiency of Bayesian Optimization and direct polynomial fitting for locating the threshold-crossing points of $\mathcal{E}(t_m, \delta t)$ from noisy measurements.
We evaluate both methods by the threshold-crossing error $\overline{|\delta t_c^* - \delta t_c|}$ across different single-point measurement noise levels $\sigma_{\mathcal{E}}$, where $\delta t_c^*$ and $\delta t_c$ denote the estimated and exact crossing points, respectively, and the overline denotes the average over all crossings of the profile.
For BO, we follow the polynomial-surrogate protocol in Appendix~\ref{app:BO_details} using $N_0 = 4$ initial uniformly spaced points and $N_{\mathrm{iter}} = 6$ iterations ($10$ samples in total).
For direct polynomial fitting, we uniformly sample $5$ step sizes over $[0, \delta t_{\max}]$ and directly fit $\mathcal{E}^*(\delta t) = a_0 + \sum_{p=3}^{6}a_p\delta t^p$.
Here, extending the polynomial fit to sixth order (five parameters) is to suppress the truncation error in the low-noise regime so that direct polynomial fitting can match the BO accuracy.
At each fixed $\sigma_{\mathcal{E}}$, both strategies are repeated over $2000$ independent trials to obtain the mean error and the interval between its 10th and 90th percentiles (enclosing the central $80\%$ of trials).

Figure~\ref{fig:bo_vs_poly} shows the results for the evolved states at $t_m = 0.29$ (two crossings) and $t_m = 0.49$ (one crossing).
Across the entire noise range, BO (red dash-dotted curves) achieves a consistently smaller crossing-point error than direct polynomial fitting (blue solid curves).
In particular, the horizontal green dashed lines mark the mean error of BO at $\sigma_{\mathcal{E}} = 0.01657$, the reference noise level used in the main text; matching this accuracy with direct polynomial fitting requires a substantially lower noise level $\sigma_{\mathcal{E}}^{(\mathrm{poly})}$.

To compare measurement budgets for locating energy threshold crossings, we combine the number of sampled step sizes ($10$ for BO versus $5$ for direct polynomial fitting) with the standard finite-shot scaling $\sigma_{\mathcal{E}}(M) \propto M^{-1/2}$ confirmed in Fig.~\hyperref[fig:DS_vs_PM]{\ref*{fig:DS_vs_PM}(a)}.
Anchored to the BO reference noise $\sigma_{\mathcal{E}} = 0.01657$ corresponding to $M_{\mathrm{BO}} \approx 1.22 \times 10^3$ shots per sample ($M_{\mathrm{BO}}^{\mathrm{tot}} \approx 1.22 \times 10^4$ in total), the per-sample shot count required at a target noise level $\sigma_{\mathcal{E}}^{(\mathrm{poly})}$ scales as $M_{\mathrm{poly}} = M_{\mathrm{BO}} (\sigma_{\mathcal{E}} / \sigma_{\mathcal{E}}^{(\mathrm{poly})})^2$.
Matching the BO mean error with direct polynomial fitting requires $\sigma_{\mathcal{E}}^{(\mathrm{poly})} \approx 3.68 \times 10^{-3}$ ($M_{\mathrm{poly}}^{\mathrm{tot}} \approx 1.24 \times 10^5$, $10.1\times$ BO) at $t_m = 0.29$, and $\sigma_{\mathcal{E}}^{(\mathrm{poly})} \approx 3.23 \times 10^{-3}$ ($M_{\mathrm{poly}}^{\mathrm{tot}} \approx 1.60 \times 10^5$, $13.1\times$ BO) at $t_m = 0.49$.
Repeating this equal-accuracy comparison independently at each of the $20$ evolution steps in Fig.~\ref{fig:fig_ADA_Trotter} and averaging the resulting shot counts $M_{\mathrm{poly}}^{\mathrm{tot}}$ directly over the $20$ steps yields a mean of $1.69 \times 10^5$ shots per step, corresponding to an average factor of $13.9\times$ relative to $M_{\mathrm{BO}}^{\mathrm{tot}} = 1.22 \times 10^4$.

For the separate variance validation step, the number of candidate step sizes evaluated for $\delta\mathcal{E}^2$ varies across evolution steps and noise realizations, so we quantify the measurement savings per variance evaluation rather than per step.
Under the same $\sigma_{\delta\mathcal{E}^2}(M) \propto M^{-1/2}$ scaling in Fig.~\hyperref[fig:DS_vs_PM]{\ref*{fig:DS_vs_PM}(b)}, where DS achieves roughly one-fifth the RMSE of PM at fixed $M$, reaching $\sigma_{\delta\mathcal{E}^2} \approx 0.0476$ with PM requires $M_{\delta\mathcal{E}^2}^{\mathrm{PM}} \approx 25 M_{\delta\mathcal{E}^2}^{\mathrm{DS}} \approx 7.5 \times 10^5$ shots per evaluation, compared with $M_{\delta\mathcal{E}^2}^{\mathrm{DS}} = 30000$ shots using DS (a ${\sim}25\times$ reduction per evaluation of the energy variance density $\delta\mathcal{E}^2$).

\bibliographystyle{apsrev4-2}
\bibliography{references}

\end{document}